\documentclass[10pt,twocolumn,letterpaper]{article}
\usepackage[margin=0.75in,columnsep=0.25in]{geometry}
\usepackage[T1]{fontenc}
\usepackage{mathptmx}
\usepackage{amsmath,amssymb}
\usepackage{graphicx}
\graphicspath{{figures/results/}}
\usepackage{booktabs}
\usepackage[font=small,labelfont=bf,labelsep=period]{caption}
\usepackage[numbers,sort&compress]{natbib}
\usepackage[colorlinks=true,allcolors=blue]{hyperref}
\usepackage{balance}

\usepackage{fancyhdr}

\newcommand{\preprint}[1]{%
    \fancypagestyle{preprintstyle}{%
        \fancyhf{}
        \fancyhead[R]{\small #1}
        \fancyfoot[C]{\thepage}
        \renewcommand{\headrulewidth}{0pt}
    }%
}

\preprint{CERN-TH-2026-379}

\newcommand{\head}[1]{\medskip\noindent\textit{#1.}---}
\newcommand{\lone}{\lambda^{(1)}_{\rho\rho\rho}}
\newcommand{\ltwo}{\lambda^{(2)}_{\rho\rho\rho}}

\makeatletter

\let\oldthebibliography\thebibliography
\renewcommand\thebibliography[1]{\oldthebibliography{#1}\setlength{\itemsep}{0pt}\setlength{\parsep}{0pt}\setlength{\parskip}{0pt}}
\makeatother

\begin{document}

\twocolumn[
\begin{center}
{\Large\bfseries The rho meson must exchange itself\par}
\vspace{2.2ex}
{\normalsize Jan Albert,$^{1}$ Johan Henriksson,$^{2}$ Leonardo Rastelli,$^{3}$ and Alessandro Vichi$^{4}$\par}
\vspace{1.2ex}
{\small\itshape
$^{1}$Princeton Center for Theoretical Science, Princeton University, Princeton, NJ 08544-0708, U.S.A.\\
$^{2}$Theoretical Physics Department, CERN, 1211 Geneva, Switzerland\\
$^{3}$C.~N.~Yang Institute for Theoretical Physics, Stony Brook University, Stony Brook, NY 11794-3840, U.S.A.\\
$^{4}$Department of Physics, University of Pisa and INFN, section of Pisa, Largo Pontecorvo 3, I-56127 Pisa, Italy\par}
\vspace{2.2ex}
\begin{minipage}{0.84\textwidth}\small
We study the scattering of rho mesons in large $N$ QCD, using crossing symmetry, unitarity and Regge boundedness, together with a gap in the parity-odd spectrum that is supported by lattice data. Taken alone, the contribution of any meson violates the Regge bound. We show that the rho must exchange itself: the allowed region in the plane of its cubic self-couplings excludes the origin.
A point on the boundary of this region,
the solution with largest ``magnetic coupling,'' contains a single rho and Regge trajectories, neither of which is imposed. The slope of its leading trajectory agrees with the large $N$ string tension measured on the lattice. A second trajectory, that of the $b_1$, and the first daughters are present as well, at masses that are not yet settled. This leads us to ask whether maximizing the magnetic coupling is the principle that selects large $N$ QCD, with our truncated four-rho system a first approximation to it.
\end{minipage}
\end{center}
\vspace{3ex}
]
\thispagestyle{preprintstyle}

\head{Introduction}Solving quantum chromodynamics (QCD) in the limit of a large number of colors $N$ is a classic open problem. The structure of the answer has long been known: we know that in this limit, mesons and glueballs become stable and infinite in number, and they scatter through tree-level amplitudes whose only singularities are the poles of single-particle exchanges~\cite{tHooft:1973alw,Witten:1979kh}. Despite this, the positions of the poles and the values of their residues are not known, apart from a sparse set of lattice results~\cite{Bali:2013kia,Perez:2020vbn,Bonanno:2025hzr}. On the other hand, the rules that the amplitudes obey are clear: crossing symmetry, unitarity, which makes the residues positive,
and a bound on their growth at high energy, dictated by Regge theory. Cast as dispersive sum rules for positive spectral densities, these rules can be explored by semidefinite programming, and the outcome is a set of rigorous bounds~\cite{Caron-Huot:2020cmc,Albert:2022oes}. Large $N$ pions have been studied in this way, through their scattering~\cite{Albert:2022oes,Fernandez:2022kzi,Albert:2023jtd,Ma:2023vgc,Li:2023qzs,Albert:2023seb,Berman:2024kdh,Cheung:2026lpv,Bocchi:2026bv,Bocchi:2026bg} and their form factors~\cite{Albert:2026ff}.

These rules for scattering amplitudes know nothing of quarks and gluons. They are obeyed by any confining gauge theory at large $N$ that breaks chiral symmetry as QCD does, and such theories are plentiful and form continuous families. The bounds delimit a large region, but the hope is that distinguished theories, large $N$ QCD first among them, sit at extremal points of this region once enough physical input is supplied. Which input, and which quantity to extremize, is part of the problem.

Here we scatter the rho, the lightest massive meson and a particle with spin $(J=1)$.\footnote{We work with a general number of flavors $N_f$. ``Rho'' denotes the whole multiplet of lightest vector mesons, in the adjoint of $U(N_f)$, and ``pion'' the multiplet of Goldstone bosons.}
The rho has a long history in this subject. In the bootstrap of the 1960s it was meant to generate itself, as a pion--pion resonance bound by the force of its own exchange~\cite{Chew:1961vsq,Zachariasen:1961zz}.
A stable rho, as at large $N$, cannot do that. What remains of self-consistency is the version due to duality~\cite{Dolen:1967jr,Veneziano:1968yb}: an amplitude built from the exchange of one meson misbehaves at high energy, and the rest of the spectrum has to cure it.

This Letter shows how much that requirement constrains the scattering of rhos at large $N$. We report three results. First, the rho cannot avoid exchanging itself:
we establish a lower bound on the overall magnitude of its self-couplings.
Second, we show that the Regge bound, violated by the self-exchange, dictates where the cure takes place.
If the rho couples as a Yang--Mills field, infinitely heavy states suffice, and we write down the exact amplitude; a non-minimal coupling, or a coupling to the pion, requires states of arbitrarily high spin at finite mass, organized in Regge trajectories. Third, we find that a solution with largest ``magnetic coupling'' stands out among the extremal ones. Without being asked to, it has a single, non-degenerate rho and arranges its states along Regge trajectories, the leading one with the slope of the large $N$ string. The companion paper~\cite{companion} contains the derivations of these and many more results.

\head{Setup}The four-rho amplitude depends on flavor through single traces of $U(N_f)$ generators, as for pions, and on the polarizations of the four rhos. Parity and the symmetries of the disk amplitude reduce its $81$ helicity components to seventeen~\cite{Bertucci:2024qzt}, and crossing reduces these to ten functions of the Mandelstam invariants.
Two rhos couple to mesons of nearly every spin, parity and charge conjugation $J^{PC}$, in general through several vertices, so that the spectral densities are matrices, of size up to $4\times4$, which unitarity requires to be positive semidefinite.
The physical amplitudes grow more slowly than $s$ at large $s$ and fixed $t$,
\begin{equation}\label{eq:Regge}
    \lim_{|s|\to\infty}\frac{\mathcal A^{\lambda_1\lambda_2\lambda_3\lambda_4}(s,t)}{s}=0\,,
\end{equation}
for all helicities $\lambda_i$, and dispersion relations with one subtraction are valid. From them we obtain a positive sum rule $g_1$, to which every exchanged state contributes and which sets our normalization,\footnote{It is the forward dispersion relation summed over helicities, with the sign of the rho pole reversed, so that all states contribute positively~\cite{companion}.}
a sum rule for the coupling of the pion, and a set of null constraints. For this work, we use $389$ null constraints.
The equations are homogeneous in the spectral densities, and we bound ratios of couplings to $g_1$, with \texttt{SDPB}~\cite{Simmons-Duffin:2015qma,Landry:2019qug}. We quote masses in units of $m_\rho$.

The rho and the massless pion enter as isolated poles. Their cubic couplings to two rhos are those of
\begin{align}\label{eq:couplings}
    \mathcal L\supset{}&-\tfrac12\lone f_{abc}\,\rho^a_\mu\rho^b_\nu F^{c,\mu\nu}
    -\tfrac13\ltwo f_{abc}\,F^{a,\nu}_{\mu}F^{b,\sigma}_{\nu}F^{c,\mu}_{\sigma}\nonumber\\
    &-\tfrac12\lambda_\pi\, d_{abc}\,\varepsilon^{\mu\nu\sigma\tau}F^a_{\mu\nu}F^b_{\sigma\tau}\pi^c\,,
\end{align}
with $F^a_{\mu\nu}\equiv\partial_\mu\rho^a_\nu-\partial_\nu\rho^a_\mu$. The first self-coupling is that of Yang--Mills theory, while the second is non-minimal. A central role is played by the \emph{magnetic coupling}
\begin{equation}\label{eq:magnetic}
    \lambda_1\equiv\tfrac12\big(\lone-m_\rho^2\ltwo\big)\,,
\end{equation}
which multiplies the Yang--Mills structure of the on-shell cubic amplitude.
It is the combination that enters the residue of the magnetic form factor of the rho at the rho pole.\footnote{It should not be confused with the gyromagnetic ratio of the rho, which also receives contributions from heavier vector mesons. Relating the two directly requires additional assumptions, such as vector meson dominance~\cite{Sakurai:1960ju}, which we do not make.}
We also use $\lambda_2\equiv m_\rho^2\ltwo$, and the angle $\theta$ defined by $\tan\theta\equiv m_\rho^2\ltwo/\lone$.
The residue of the rho pole is a $2\times2$ matrix in the space of the two couplings. A single rho has a residue of rank one; a generic positive matrix describes two degenerate vector mesons.

Above these poles, we leave the spectrum free, subject to two gaps. Parity-even states with $J\leq4$ lie above a cutoff $M^2$, which we vary, starting from the mass of the rho $M^2=1.001$. All other states, and in particular all the parity-odd ones, lie above the two-rho threshold, $s\geq4.01$.
On the lattice at large $N$, the lightest parity-odd states above the pion and the rho, their first excitations, lie above this threshold~\cite{Bali:2013kia,Bonanno:2025hzr}.
No mass of an exchanged state and no Regge slope is used as input.

\begin{figure}[t]
\centering
\includegraphics{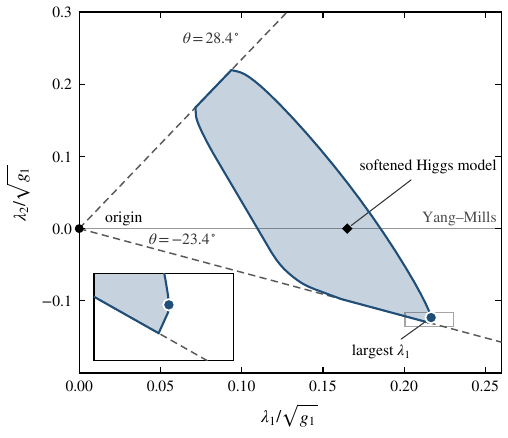}
\caption{Allowed region (shaded) for the couplings of a single rho, at $M^2=1.001$. In each direction the coupling lies between a lower and an upper bound, and the origin is excluded. The dashed lines are the last allowed directions, $\theta\simeq28.4^\circ$ and $-23.4^\circ$. The diamond is the softened Higgs model~\eqref{eq:higgs} at $M_\varphi^2=4$, where its coupling is largest, and the dot is the solution with the largest magnetic coupling $\lambda_1$ when the residue of the rho is left free. The inset enlarges the lower corner.}
\label{fig:region}
\end{figure}

\begin{table}[b]
\centering\small
\begin{tabular}{@{}llp{0.47\columnwidth}l@{}}
\toprule
exchange & growth & term of order $s$ that remains & at $\infty$\\
\midrule
$\rho$, $\lone$ & $s^2$ & helicity-conserving pole and a constant, both positive & yes\\
$\rho$, $\ltwo$ & $s^2$ & helicity-changing pole & no\\
$\pi$ & $s$ & constant, negative & no\\
\bottomrule
\end{tabular}
\caption{The three exchanges, their growth at large $s$, and what remains at order $s$ once contact terms have removed the faster growth. The last column says whether infinitely heavy states alone can complete the exchange, that is, whether~\eqref{eq:impact} holds.}
\label{tab:cases}
\end{table}

\head{Where the rho Reggeizes}
In pion scattering, the exchange of a scalar obeys the spin-one Regge bound by itself, and nothing else has to be exchanged. The rho exchange, in turn, violates the bound marginally but can be cured with states at infinity \cite{Albert:2022oes}. Higher-spin states violate the bound by a power of $s$ and require full Regge trajectories at finite mass \cite{Albert:2023seb}.

In rho scattering the polarizations of the external states add powers of $s$, and no exchange obeys the Regge bound by itself. The exchange of the rho computed from \eqref{eq:couplings} grows as $s^2$ with either coupling, and the exchange of a scalar, or of the pion, grows as $s$.
What distinguishes one exchange from another is what it takes to repair it (Table~\ref{tab:cases}).

The growth of order $s^2$ of the rho self-exchanges is polynomial in $t$ and can be removed by local contact terms, leaving growth of order $s$. Neither this growth nor that of the pion exchange can be removed by further contact interactions. Growth of order $s$ is marginal. Can it be cured by infinitely heavy states, as in~\cite{Albert:2022oes}? 

A criterion to answer this question is as follows.
Denote by $F(t)$ the coefficient of the term of order $s$ in the high-energy limit of one of these amplitudes. We view it as a matrix in the helicities of the two incoming and two outgoing rhos. If the Regge growth is to be tamed by new states at infinity, a dispersion relation in $s$ at fixed $t$ requires that the term $F(t)\,s$ be reproduced by a sum over the poles of these heavy states, 
\begin{equation}\label{eq:marginal}
    F(t) = \lim_{m_X\to \infty} \sum_X \frac{R_X(t)}{m_X^4}\,.
\end{equation}
Here $X$ runs over the heavy states, and the residues $R_X(t)$ are products of three-point couplings and Wigner-$d$ functions; at $t=0$ they are positive semidefinite matrices.

It is convenient to organize the sum over heavy states $X$ by their associated impact parameter $b_X \simeq (2J_X+1)/m_X$. Introducing a suitable (positive-semidefinite) density $w(\vec b)$ of $X$-states with impact parameter $b$ weighted by their couplings, and using the large $m$, fixed $b$, limit of the Wigner-$d$ matrices, one can rewrite \eqref{eq:marginal} as the condition
\begin{equation}\label{eq:impact}
    F(t)=\int d^2b\;e^{i\vec q\cdot\vec b}\,w(\vec b)\,,\qquad w(\vec b)\succeq0\,,
\end{equation}
with $t=-\vec q^{\,2}$, where $\vec q$ and $\vec b$ are two-dimensional vectors, the transverse momentum and the impact parameter.
That is, the linear growth $F(t)s$ can be removed by states at infinity only if $F(t)$ is the Fourier transform of a positive matrix. This is a nontrivial constraint. 
A pole $F(t)=1/(m^2-t)$, for instance, as in the rho exchange in pion scattering, passes this test, because it is the transform of the Bessel function $K_0(mb)>0$. A constant is the transform of a delta function at $b=0$, a state of spin zero at infinity, and it must be a positive matrix.

A rho self-exchange with Yang--Mills coupling also passes this test. The contact term that reduces the growth from $s^2$ to $s$ is the quartic vertex of Yang--Mills theory. Then $F(t)$ contains the pole of the rho in the $t$-channel, which conserves the helicities with positive coefficients, and a positive constant in the amplitude of four longitudinal rhos. Both satisfy~\eqref{eq:impact}.
The constant is supplied by a scalar, a Higgs boson~$\varphi$, which may have any mass $M_\varphi$. 
The pole is cured by an infinite tower of spins at infinite mass, as in the completion of the rho in pion scattering \cite{Albert:2022oes}.

Denoting by $\mathcal M_{\rho,\varphi}$ the four-rho amplitude of Yang--Mills theory with gauge coupling $g_{\rm YM}$ and this Higgs field, the UV-completed amplitude satisfying the Regge bound~\eqref{eq:Regge} reads
\begin{equation}\label{eq:softened}
    \mathcal M_{\text{soft}}=\frac{M_\infty^4}{(M_\infty^2-s)(M_\infty^2-t)}\;\mathcal M_{\rho,\varphi}\,.
\end{equation}
When $M_\infty\to\infty$ its poles at $M_\infty^2$ move to infinity, where they still contribute to $g_1$, but to no coupling at finite mass. In this \emph{softened Higgs model}, the rho and the scalar are the only states of finite mass. The rho contributes $\tfrac{51}{8}\,g_{\rm YM}^2$ to $g_1$ and the tower at infinity $\tfrac{11}{4}\,g_{\rm YM}^2$, the scalar less than either.
The model solves all our constraints exactly, with $\lambda_1=g_{\rm YM}/2$ and
\begin{equation}\label{eq:higgs}
    \frac{\lambda_1^2}{g_1}=\Big(37-\frac{2}{M_\varphi^2}+\frac{4}{M_\varphi^4}\Big)^{-1}\leq\frac{4}{147}\simeq0.027\,.
\end{equation}
The maximum is reached at $M_\varphi^2=4$, and for any scalar heavier than the rho, $M_\varphi^2> 1$, the ratio is larger than $1/39$. The model has no trajectories.

The other two exchanges in four-rho scattering do not pass the test. With the non-minimal coupling $\lambda^{(2)}_{\rho\rho\rho}$, the $t$-pole that remains in the coefficient of order $s$ changes the helicity of each rho by up to two units. Between the states of opposite helicities, $|{+}{-}\rangle$ and $|{-}{+}\rangle$, its transform has $K_0$ on the diagonal and $K_4$ off it, and since $K_4/K_0$ grows without bound at small $b$, positivity of $w(\vec b)$ fails whenever $\ltwo\neq0$.
Thus one would need states of finite mass (with spin two and higher) to cure this exchange. The exchange of the pion leaves a constant in $F(t)$, with the wrong sign to satisfy~\eqref{eq:impact}, which no contact term with up to four derivatives can remove.
The pion has to be outweighed by states of finite mass and unnatural parity, $P=-(-1)^J$, the family to which it belongs together with the $b_1$. In both cases the new states have spin, and their exchanges must be repaired in turn, furnishing full Regge trajectories.

In conclusion, the rho must Reggeize in four-rho scattering. With the Yang--Mills coupling, the rho Reggeizes at infinity, and no other finite-mass states are needed. With $\ltwo$ or $\lambda_\pi$ switched on, trajectories must appear at finite mass.

\begin{figure}[t]
\centering
\includegraphics{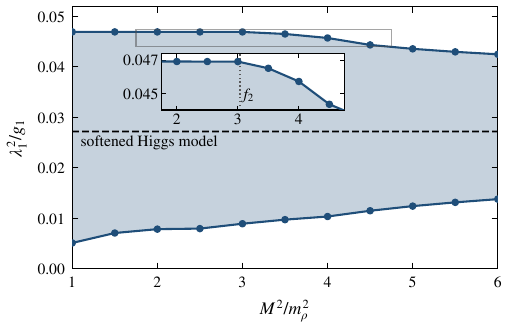}
\caption{Upper and lower bounds on the magnetic coupling of the rho, $\lambda_1^2/g_1$, as functions of the parity-even cutoff $M^2$, with the residue of the rho left free. The dots are the computed points, and the shaded band is allowed. The dashed line is the softened Higgs model. The upper bound is constant up to $M^2\simeq3$, where the cutoff reaches the spin-two state of the extremal solution (dotted line in the inset), and then decreases. For $M^2>4.01$ all gaps are raised together with the cutoff.}
\label{fig:bounds}
\end{figure}

\begin{figure*}[t]
\centering
\includegraphics{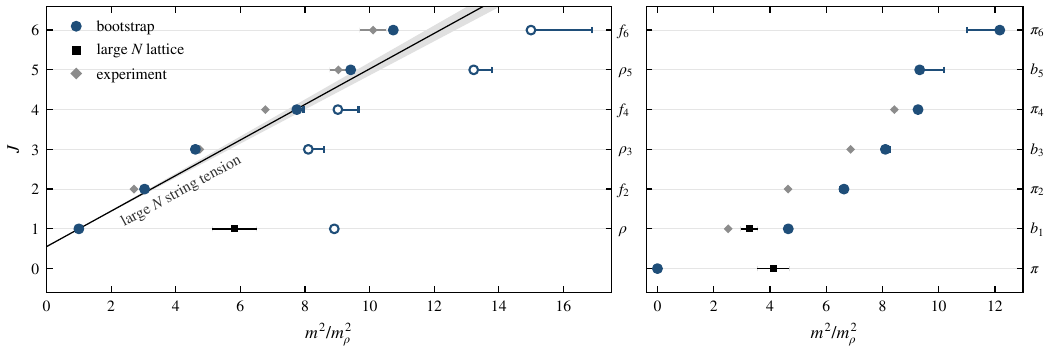}
\caption{Leading (filled) and second (open) states of each spin in the solution with the largest magnetic coupling, at $M^2=1.001$, for the natural-parity family containing the rho (left) and the unnatural-parity family containing the pion (right). Bars show how far the states move when $M^2$ is raised to $3$; they are not uncertainties. Gray band: trajectory through the rho with the slope of the large $N$ string~\cite{Perez:2020vbn}. Black squares: large $N$ lattice in the chiral limit~\cite{Bonanno:2025hzr}. Gray diamonds: experiment~\cite{ParticleDataGroup:2020ssz}. The rho sets the units, and the massless pion is an input.}
\label{fig:spectrum}
\end{figure*}

\head{The rho must exchange itself}We now turn to numerical bounds. In Fig.~\ref{fig:region}, we impose the existence of a single rho, and fix the angle $\theta$. For each direction, we bound the norm in coupling space, normalized by $\sqrt{g_1}$ from above and from below, and determine an allowed region. Remarkably, all allowed directions are confined in a wedge, $-23.4^\circ\lesssim\theta\lesssim28.4^\circ$, that is $-0.61\lesssim\lambda_2/\lambda_1\lesssim2.3$, and for any angle in this wedge we find both lower and upper bounds! 
The softened Higgs model lies inside the region, as it must.

The region does not contain the origin. In pion scattering the rho can be absent \cite{Albert:2022oes}. Here it cannot: whatever the ratio of its two couplings, a rho cannot scatter consistently by exchanging other mesons only. At $\theta=0$, a lower bound equal to $94\%$ of the numerical one is proven in exact arithmetic~\cite{companion}. In terms of the magnetic coupling, and with no condition on the rank of the residue,
\begin{equation}\label{eq:lower}
    \frac{\lambda_1^2}{g_1}\geq0.0051\,,
\end{equation}
at $M^2=1.001$. The bound is rigorous, and it becomes stronger when the cutoff is raised, reaching $0.0138$ at $M^2=6$ (Fig.~\ref{fig:bounds}).
The softened Higgs model, with $\lambda_1^2/g_1>1/39$, lies well above it.

\head{The largest magnetic coupling}How large can the magnetic coupling be? As discussed above, curing a rho exchange proportional to $\lambda_1$ requires no state of finite mass, and one might expect the maximum to be attained by the softened Higgs model. It is not. With the residue of the rho left free, and with $542$ null constraints, we~find
\begin{equation}\label{eq:upper}
    \frac{\lambda_1^2}{g_1}\leq0.0467\,,
\end{equation}
which is $1.72$ times the largest value in~\eqref{eq:higgs}.
The solution that saturates this bound has four properties, none of which was imposed:

(\textit{i}) Its residue at $s=1$ has rank one. The smaller eigenvalue vanishes to the accuracy of the solver, which means that the solution contains a single rho.
(\textit{ii}) It has non-zero values of the other two couplings, with $\lambda_2/\lambda_1\simeq-0.57$, that is $\theta\simeq-21.7^\circ$, and with $\lambda_\pi^2/g_1\simeq0.054$.
It lies on the outer boundary of the region of Fig.~\ref{fig:region}, just above its lower corner. (\textit{iii})~The bound does not depend on the cutoff. As $M^2$ is raised from $1$ to $3$ it changes by $0.02\%$ (Fig.~\ref{fig:bounds}), and the angle and the pion coupling stay where they are.
The plateau ends when the cutoff meets the spin-two $J^{PC}=2^{++}$ state of the solution itself, at $m^2\simeq3$, a value which is set by the solution, and not taken as an input.
And (\textit{iv}) its states form Regge trajectories, including the beginning of a daughter trajectory, to which we return below.

The factor $1.72$ has a simple origin. The pole of the rho contributes $c(r)\,\lambda_1^2$ to $g_1$, with $r=\lambda_2/\lambda_1$ and
\begin{equation}\label{eq:cost}
    c(r)=\frac{51}{2}+\frac{27}{2}\,r+\frac{27}{8}\,r^2\,,\qquad
    \frac{\lambda_1^2}{g_1}=\frac{1}{c(r)}\,\frac{g_1|_\rho}{g_1}\,.
\end{equation}
The magnetic coupling is large when the cost $c(r)$ is small, and when the rho carries a large share of the normalization. In the softened Higgs model the cost is $c=51/2$ and the share of the rho is $69\%$; the tower at infinity takes most of the rest. At the maximum, the cost is $18.9$ and the share is $89\%$.
Regge trajectories at finite mass complete the exchange of the rho at a lower price than states at infinity do, and almost nothing is left far away: the states heavier than $50\,m_\rho^2$ carry about one percent of $g_1$.

The other couplings behave differently. The largest $\lambda_2$ and the largest $\lambda_\pi$ are reached by solutions with two degenerate rhos, and their bounds have kinks; for $\lambda_2$, we have verified that the position of the kink is set by the parity-odd gap~\cite{companion}. The bound on $\lambda_1$ has no such kink. It is flat until the cutoff reaches a state of the solution itself.

\head{Regge trajectories}The spectrum of an extremal solution is read off from the optimal functional. It is not a rigorous bound, and it settles more slowly than the bound as constraints are added. For the solution at the maximum it is sparse and orderly (Fig.~\ref{fig:spectrum}).

The mesons of natural parity form a single trajectory through the rho: an $f_2$ at $m^2\simeq3.0$, a $\rho_3$ at $4.6$, an $f_4$ at $7.7$, a $\rho_5$ at $9.4$ and an $f_6$ at $10.7$.
Through spin four its slope is $\Delta J/\Delta m^2\simeq0.45$. The string tension of large $N$ QCD, measured on the lattice, gives $\alpha' m_\rho^2=0.447(18)$~\cite{Perez:2020vbn}.
Our assumptions know nothing about this number. The trajectory was not put in, and neither was its slope. The $\rho_3$ lies close to the physical one, at $4.75$, and the $f_2$ is heavier than the physical one, at $2.71$; neither has been measured at large $N$.

The leading trajectory is not alone. At each spin from three to six there is a second state, below the leading trajectory (open circles in Fig.~\ref{fig:spectrum}). This is the beginning of a daughter trajectory, which the extremal solutions of pion scattering did not populate~\cite{Albert:2023seb}. The second states are less well determined than the leading ones, as we discuss below.

The mesons of unnatural parity form another trajectory, $b_1$, $\pi_2$, $b_3$, $\pi_4$, ..., as the Regge bound requires once the pion couples. It is steeper than the first, and it is displaced upwards away from the pion: its $b_1$ is at $m^2\simeq4.7$, where the lattice finds $3.2$--$3.6$~\cite{Bali:2013kia,Bonanno:2025hzr}.
The third family of ordinary mesons, that of the $a_1$ and the $\rho_2$, is less orderly: its states do not line up, and it still moves with the cutoff.
The sectors with exotic quantum numbers are almost empty, and yet they cannot be removed: without them, and with the same gaps, the problem has no solution~\cite{companion}.

How much of this is put in by the gaps? To test this, we vary the gaps. Raising the parity-even cutoff from $1$ to $3$ changes the bound on $\lambda_1$ by only $0.02\%$; the leading states move by less than three percent, and the $b_1$ not at all.
Raising the parity-odd gaps from $4.01$ to $4.5$, at the neighboring angle $\theta\simeq-21.3^\circ$, lowers the bound by half a percent and moves the $f_2$ by five percent; the $\rho_3$ then sits on the new gap. The slope does not depend on the $\rho_3$: the rho, the $f_2$ and the $f_4$ alone give $0.44$.

\head{Discussion}The consistency of rho scattering has much more content than one might have expected. The rho must exchange itself: its self-couplings are confined to the region of Fig.~\ref{fig:region}, which excludes the origin, and its magnetic coupling to the band of Fig.~\ref{fig:bounds}. The Regge bound separates the exchanges that can be completed at infinity, and are exactly solvable, from those that force trajectories at finite mass. And maximizing the magnetic coupling delivers, with no further input, a single rho, a bound that is insensitive to the cutoff up to a state of the solution itself, and Regge trajectories in two channels, the leading one with the slope of the large $N$ string.

This raises a sharp question: is the four-rho amplitude of large $N$ QCD the one with the largest magnetic coupling? Along the leading trajectory the solution looks like large $N$ QCD. Its second trajectory, that of the $b_1$, lies above the lattice values. In our study, we used a finite set of null constraints and considered the four-rho system alone. The bound~\eqref{eq:upper} is obtained with $542$ null constraints, the figures with $389$. Going from $389$ to $542$, the bound decreases by half a percent and the leading states move by a few percent (the $b_1$ comes down by five, towards the lattice), while the second states move by up to thirty percent~\cite{companion}. Whether the four-rho system, solved exactly, would put the remaining families in place, or whether other channels are needed, we do not know. Short of that, two steps are within reach.

The first is to enlarge the system. In the mixed system of pions and rhos, on which work is in progress, the same maximization is subject to more constraints: in four-rho scattering the $a_1$ and the $b_1$ enter only through their couplings to two rhos, and carry little of the normalization; in the scattering of a pion and a rho they are exchanged directly, through the couplings that dominate their decays in nature, $a_1\to\rho\pi$ and $b_1\to\omega\pi$~\cite{ParticleDataGroup:2020ssz}. The second is a test of the proposal that does not involve the spectrum. Our solution has $\lambda_2/\lambda_1\simeq-0.57$, whereas a Yang--Mills field has $\lambda_2=0$. The two couplings are fixed by the residues of the magnetic and quadrupole form factors of the rho at the rho pole~\cite{companion}, and a determination of these residues would test the proposal directly.

Whatever the answer, the mechanism is established. With the spectrum above the rho left free, the consistency of rho scattering forces the rho to exchange itself, and forces Regge trajectories into existence, in more than one channel at a time.

\balance

\head{Acknowledgments}%
We thank Nima Arkani-Hamed, Francesco Bertucci, Hans Bijnens, Simon Caron-Huot, Gabriel Cuomo, Brian McPeak, Alex Pomarol, Sara Ricossa and Francesco Riva for discussions.
We used Claude (Anthropic) and ChatGPT (OpenAI) as assistive tools; their role is described in~\cite{companion}.
JA acknowledges partial support from Simons Foundation grant 917464 (Simons Collaboration on Confinement and QCD Strings).
JH received funding from the ERC under the European Union's Horizon 2020 programme (grant agreement No.~949077).
The work of LR is supported in part by NSF grant PHY-2513893 and by the Simons Foundation grant 681267 (Simons Investigator Award).
AV is partially supported by MUR through the FIS Advanced Grant (FIS-2024-05507) and the PRIN~2022 project 20223ANFHR.

{\footnotesize\setlength{\itemsep}{0pt}\setlength{\parsep}{0pt}
\bibliographystyle{JHEP}
\bibliography{Letter}}

@unpublished{companion,
    author = "Albert, Jan and Henriksson, Johan and Rastelli, Leonardo and Vichi, Alessandro",
    title = "{The self-consistent rho: vector meson scattering at large $N$}",
    note = "to appear"
}

@article{tHooft:1973alw,
    author = "'t Hooft, Gerard",
    editor = "Taylor, J. C.",
    title = "{A Planar Diagram Theory for Strong Interactions}",
    reportNumber = "CERN-TH-1786",
    doi = "10.1016/0550-3213(74)90154-0",
    journal = "Nucl. Phys. B",
    volume = "72",
    pages = "461",
    year = "1974"
}

@article{Witten:1979kh,
    author = "Witten, Edward",
    title = "{Baryons in the 1/n Expansion}",
    reportNumber = "HUTP-79-A007",
    doi = "10.1016/0550-3213(79)90232-3",
    journal = "Nucl. Phys. B",
    volume = "160",
    pages = "57--115",
    year = "1979"
}

@Article{Bali:2013kia,
  author        = {Bali, Gunnar S. and Bursa, Francis and Castagnini, Luca and Collins, Sara and Del Debbio, Luigi and Lucini, Biagio and Panero, Marco},
  journal       = {JHEP},
  title         = {{Mesons in large-$N$ QCD}},
  year          = {2013},
  pages         = {071},
  volume        = {06},
  archiveprefix = {arXiv},
  doi           = {10.1007/JHEP06(2013)071},
  eprint        = {1304.4437},
  primaryclass  = {hep-lat},
  reportnumber  = {HIP-2013-01-TH},
}

@Article{Perez:2020vbn,
  author        = {P\'erez, Margarita Garc\'\i{}a and Gonz\'alez-Arroyo, Antonio and Okawa, Masanori},
  journal       = {JHEP},
  title         = {{Meson spectrum in the large $N$ limit}},
  year          = {2021},
  pages         = {230},
  volume        = {04},
  archiveprefix = {arXiv},
  doi           = {10.1007/JHEP04(2021)230},
  eprint        = {2011.13061},
  primaryclass  = {hep-lat},
  reportnumber  = {IFT-UAM/CSIC-20-110, HUPD-2003, FTUAM-20-13},
}

@Article{Bonanno:2025hzr,
  author        = {Bonanno, Claudio and Garc{\'\i}a P{\'e}rez, Margarita and Gonz{\'a}lez-Arroyo, Antonio and Ishikawa, Ken-Ichi and Okawa, Masanori},
  journal       = {JHEP},
  title         = {{Non-perturbative determination of meson masses and low-energy constants in large-$N$ QCD}},
  year          = {2025},
  pages         = {096},
  volume        = {12},
  archiveprefix = {arXiv},
  doi           = {10.1007/JHEP12(2025)096},
  eprint        = {2508.05446},
  primaryclass  = {hep-lat},
  reportnumber  = {HUPD-2505, IFT-UAM/CSIC-25-83},
}

@Article{Caron-Huot:2020cmc,
  author        = {Caron-Huot, Simon and Van Duong, Vincent},
  journal       = {JHEP},
  title         = {{Extremal effective field theories}},
  year          = {2021},
  pages         = {280},
  volume        = {05},
  archiveprefix = {arXiv},
  doi           = {10.1007/JHEP05(2021)280},
  eprint        = {2011.02957},
  primaryclass  = {hep-th},
}

@article{Albert:2022oes,
    author = "Albert, Jan and Rastelli, Leonardo",
    title = "{Bootstrapping pions at large N}",
    eprint = "2203.11950",
    archivePrefix = "arXiv",
    primaryClass = "hep-th",
    reportNumber = "YITP-SB-2022-07",
    doi = "10.1007/JHEP08(2022)151",
    journal = "JHEP",
    volume = "08",
    pages = "151",
    year = "2022"
}

@Article{Albert:2023jtd,
  author        = {Albert, Jan and Rastelli, Leonardo},
  journal       = {JHEP},
  title         = {{Bootstrapping pions at large $N$. Part II. Background gauge fields and the chiral anomaly}},
  year          = {2024},
  pages         = {039},
  volume        = {09},
  archiveprefix = {arXiv},
  doi           = {10.1007/JHEP09(2024)039},
  eprint        = {2307.01246},
  primaryclass  = {hep-th},
  reportnumber  = {YITP-SB-2023-15},
}

@Article{Albert:2023seb,
  author        = {Albert, Jan and Henriksson, Johan and Rastelli, Leonardo and Vichi, Alessandro},
  journal       = {JHEP},
  title         = {{Bootstrapping mesons at large $N$: Regge trajectory from spin-two maximization}},
  year          = {2024},
  pages         = {172},
  volume        = {09},
  archiveprefix = {arXiv},
  doi           = {10.1007/JHEP09(2024)172},
  eprint        = {2312.15013},
  primaryclass  = {hep-th},
  reportnumber  = {YITP-SB-2023-41},
}

@article{Albert:2026ff,
    author = "Albert, Jan and Kosva, Dilara and Rastelli, Leonardo",
    title = "{Bootstrapping Pion Form Factors at Large $N$}",
    eprint = "2606.19420",
    archivePrefix = "arXiv",
    primaryClass = "hep-th",
    month = "6",
    year = "2026"
}

@article{Chew:1961vsq,
    author = "Chew, Geoffrey F. and Mandelstam, Stanley",
    title = "{Theory of the low-energy pion-pion interaction. II}",
    doi = "10.1007/BF02733371",
    journal = "Nuovo Cim.",
    volume = "19",
    pages = "752--776",
    year = "1961"
}

@article{Zachariasen:1961zz,
    author = "Zachariasen, Fredrik",
    title = "{Self-consistent calculation of the mass and width of the $J=1$, $T=1$, $\pi\pi$ resonance}",
    journal = "Phys. Rev. Lett.",
    volume = "7",doi = "10.1103/PhysRevLett.7.112",
    pages = "112--113",
    year = "1961"
}

@Article{Dolen:1967jr,
  author  = {Dolen, R. and Horn, D. and Schmid, C.},
  journal = {Phys. Rev.},
  title   = {{Finite energy sum rules and their application to $\pi N$ charge exchange}},
  year    = {1968},
  pages   = {1768--1781},
  volume  = {166},
  doi     = {10.1103/PhysRev.166.1768},
}

@article{Veneziano:1968yb,
    author = "Veneziano, G.",
    title = "{Construction of a crossing-symmetric, Regge behaved amplitude for linearly rising trajectories}",
    journal = "Nuovo Cim. A",
    volume = "57",
    pages = "190--197",
    year = "1968",
  doi     = {10.1007/BF02824451},
}

@article{Bertucci:2024qzt,
    author = "Bertucci, Francesco and Henriksson, Johan and McPeak, Brian and Ricossa, Sergio and Riva, Francesco and Vichi, Alessandro",
    title = "{Positivity bounds on massive vectors}",
    eprint = "2402.13327",
    archivePrefix = "arXiv",
    primaryClass = "hep-th",
    doi = "10.1007/JHEP12(2024)051",
    journal = "JHEP",
    volume = "12",
    pages = "051",
    year = "2024"
}

@article{Simmons-Duffin:2015qma,
    author = "Simmons-Duffin, David",
    title = "{A Semidefinite Program Solver for the Conformal Bootstrap}",
    eprint = "1502.02033",
    archivePrefix = "arXiv",
    primaryClass = "hep-th",
    doi = "10.1007/JHEP06(2015)174",
    journal = "JHEP",
    volume = "06",
    pages = "174",
    year = "2015"
}

@article{Landry:2019qug,
    author = "Landry, Walter and Simmons-Duffin, David",
    title = "{Scaling the semidefinite program solver SDPB}",
    eprint = "1909.09745",
    archivePrefix = "arXiv",
    primaryClass = "hep-th",
    reportNumber = "CALT-TH 2019-038",
    month = "9",
    year = "2019"
}

@Article{ParticleDataGroup:2020ssz,
  author        = {Zyla, P. A. and others},
  journal       = {Prog. Theor. Exp. Phys.},
  title         = {{Review of Particle Physics}},
  year          = {2020},
  number        = {8},
  pages         = {083C01},
  volume        = {2020},
  collaboration = {Particle Data Group},
  doi           = {10.1093/ptep/ptaa104},
}

@article{Fernandez:2022kzi,
    author = "Fernandez, Clara and Pomarol, Alex and Riva, Francesco and Sciotti, Francesco",
    title = "{Cornering large-$N_c$ QCD with positivity bounds}",
    eprint = "2211.12488",
    archivePrefix = "arXiv",
    primaryClass = "hep-th",
    doi = "10.1007/JHEP06(2023)094",
    journal = "JHEP",
    volume = "06",
    pages = "094",
    year = "2023"
}

@article{Ma:2023vgc,
    author = "Ma, Teng and Pomarol, Alex and Sciotti, Francesco",
    title = "{Bootstrapping the chiral anomaly at large $N_c$}",
    eprint = "2307.04729",
    archivePrefix = "arXiv",
    primaryClass = "hep-th",
    doi = "10.1007/JHEP11(2023)176",
    journal = "JHEP",
    volume = "11",
    pages = "176",
    year = "2023"
}

@article{Li:2023qzs,
    author = "Li, Yue-Zhou",
    title = "{Effective field theory bootstrap, large-$N$ $\chi$PT and holographic QCD}",
    eprint = "2310.09698",
    archivePrefix = "arXiv",
    primaryClass = "hep-th",
    doi = "10.1007/JHEP01(2024)072",
    journal = "JHEP",
    volume = "01",
    pages = "072",
    year = "2024"
}

@article{Bocchi:2026bv,
    author = "Bocchi, Sebastiano and Vichi, Alessandro",
    title = "{Primal bootstrap for pion scattering at large $N_c$}",
    eprint = "2606.14676",
    archivePrefix = "arXiv",
    primaryClass = "hep-th",
    year = "2026"
}

@article{Bocchi:2026bg,
    author = "Bocchi, Sebastiano and Guerrieri, Andrea",
    title = "{Large $N$ hadron scattering bootstrap: massive pions and glueballs}",
    eprint = "2610.31578",
    archivePrefix = "arXiv",
    primaryClass = "hep-th",
    year = "2026"
}

@article{Cheung:2026lpv,
    author = "Cheung, Clifford and Jeong, Jaehoon and Ko, Pyungwon and Pomarol, Alex and Remmen, Grant N. and Sciotti, Francesco",
    title = "{Multipositivity Constrains the Chiral Lagrangian}",
    eprint = "2605.21582",
    archivePrefix = "arXiv",
    primaryClass = "hep-th",
    reportNumber = "CALT-TH 2026-019, KIAS-Q26009",
    month = "5",
    year = "2026"
}

@article{Berman:2024kdh,
    author = "Berman, Justin",
    title = "{Analytic bounds on the spectrum of crossing symmetric S-matrices}",
    eprint = "2410.01914",
    archivePrefix = "arXiv",
    primaryClass = "hep-th",
    reportNumber = "LCTP-24-16",
    doi = "10.1007/JHEP08(2025)066",
    journal = "JHEP",
    volume = "08",
    pages = "066",
    year = "2025"
}

@article{Sakurai:1960ju,
    author = "Sakurai, J. J.",
    title = "{Theory of strong interactions}",
    doi = "10.1016/0003-4916(60)90126-3",
    journal = "Annals Phys.",
    volume = "11",
    pages = "1--48",
    year = "1960"
}

\end{document}